\documentclass[superscriptaddress,twocolumn,showpacs]{revtex4-2}
\usepackage{amssymb}
\usepackage{amsmath}
\usepackage[dvipdfmx]{graphicx}
\DeclareUnicodeCharacter{FF0C}{,}
\usepackage{color}
\usepackage{dcolumn}
\usepackage{amsmath}
\usepackage{lipsum}
\usepackage{dsfont}
\usepackage{epsfig}
\usepackage{soul}
\usepackage{bm}
\usepackage{amssymb}
\usepackage[dvipsnames]{xcolor}

\begin{document}
\title{Inducing and relocating topological edge modes via spatially modulated nonlinearity}
\author{Weijian Jiao}
\email{wjiao@tongji.edu.cn}
\affiliation{School of Aerospace Engineering and Applied Mechanics, Tongji University, Shanghai 200092, China}
\affiliation{Shanghai Institute of Aircraft Mechanics and Control,  Shanghai, 200092, China}
\author{Siyu Chen}
\author{Wenbo Li}
\affiliation{School of Aerospace Engineering and Applied Mechanics, Tongji University, Shanghai 200092, China}
\affiliation{Shanghai Institute of Aircraft Mechanics and Control,  Shanghai, 200092, China}
\author{Qiguang He}
\email{qghe@mae.cuhk.edu.hk}
\affiliation{Department of Mechanical and Automation Engineering, The Chinese University of Hong Kong, Hong Kong SAR 999077, China}
\author{Tieding Guo}
\email{guotd@tongji.edu.cn}
\affiliation{School of Aerospace Engineering and Applied Mechanics, Tongji University, Shanghai 200092, China}
\affiliation{Shanghai Institute of Aircraft Mechanics and Control,  Shanghai, 200092, China}

\begin{abstract}
In this work, we report the emergence of amplitude-induced interfaces in 1D lattices with spatially modulated nonlinearity, which give rise to a new type of nonlinear topological edge modes (TEMs) that completely vanish in the linear regime. We theoretically reveal and numerically corroborate the amplitude- and wavenumber-dependent spatial patterns of these nonlinear TEMs, as opposed to linear TEMs. Moreover, we further leverage alternating nonlinearity to control the location of nonlinear interfaces along with their TEMs in lattices embedded with initial linear interfaces. The presented findings open new paradigms of nonlinear topological physics beyond mere perturbative extensions of linear topological phenomena, and also demonstrate the potential of exploiting nonlinearity for novel control of TEMs without resorting to any external intervention. 

\end{abstract}

\maketitle

Inspired by topologically protected phenomena in quantum systems \cite{hasan2010colloquium,moore2010birth}, researchers have realized acoustic and mechanical analogs that exhibit unique wave manipulation capabilities \cite{bertoldi2017flexible,Xue_NRM2022}. One direction is to break time-reversal symmetry to realize unidirectional edge states in mechanical systems, which are analogous to the quantum Hall effect \cite{nash2015topological,wang2015topological}. Another direction is to realize analogs of the quantum spin Hall effect that do not break time reversal symmetry and only employ passive treatments \cite{Süsstrunk_Science2015,He_NP2016}. Along this line, the
quantum valley Hall effect exploits valley states instead of spin states by breaking space-inversion symmetry, which is more practical to implement in classical systems \cite{pal2017edge,vila2017observation,Jihong_PRA2019,Zhang_PRB2020,Lee_PRApplied2024}.

Considering nonlinearity in topological systems can lead to interesting amplitude-dependent dynamic properties. Under weakly nonlinear assumptions, it usually induces minor degrees of dispersion corrections to existing linear topological modes, thus enabling tuning capabilities for wave manipulation \cite{Pal_PRE1018,Vila_PTB2019}. Moreover, a few studies extend the analysis to strongly nonlinear systems to explore nonlinearity-induced topological phase transitions \cite{zhou2022topological,sone2024nonlinearity,yang2024hall} and instabilities \cite{Rajesh_PRB2021,Tempelman_PRB2021,Jezequel_PRB_2022,Li_PRApplied2026}.

Notably, some recent papers have presented some unusual weakly nonlinear behaviors, which break the notion that weak nonlinearity can only give rise to minor corrections to the existing linear properties. Most of these studies exploit spatially alternating nonlinearity to achieve purely nonlinear dynamic phenomena that are completely disconnected from linear analysis, including bandgap switching \cite{bae2025opening,Jiao_PRB2025}, band crossing and merging \cite{yi2024,fronk2026dispersion}, and nonreciprocal wave propagation \cite{bae2026inherent}. 

In this work, we introduce a new strategy to realize phononic analog of the quantum valley Hall effect by leveraging spatially modulated nonlinearity in 1D lattices, in which a new type of weakly nonlinear topological edge modes (TEMs) emerges. In contrast to previously reported weakly nonlinear TEMs that are perturbative extensions of linear ones \cite{Pal_PRE1018,Vila_PTB2019}, this new type of nonlinear TEMs intrinsically stems from nonlinearity, which  are ``invisible" in the linear regime (i.e., they vanish at low wave amplitudes). Specifically, we first theoretically uncover the existence of such nonlinear TEMs and their unusual amplitude- and wavenumber-dependent properties, as opposed to the linear ones. We then perform numerical simulations to corroborate these theoretical findings in finite-sized lattices with periodic boundary conditions. Last, we further exploit nonlinear cells of alternating types to control the location of nonlinear interfaces and the associated TEMs in lattices embedded with initial linear interfaces, demonstrating the potential for novel manipulation of TEMs without resorting to any external intervention. 

\begin{figure}[htbp]
    \centerline{ \includegraphics[width=0.5\textwidth]{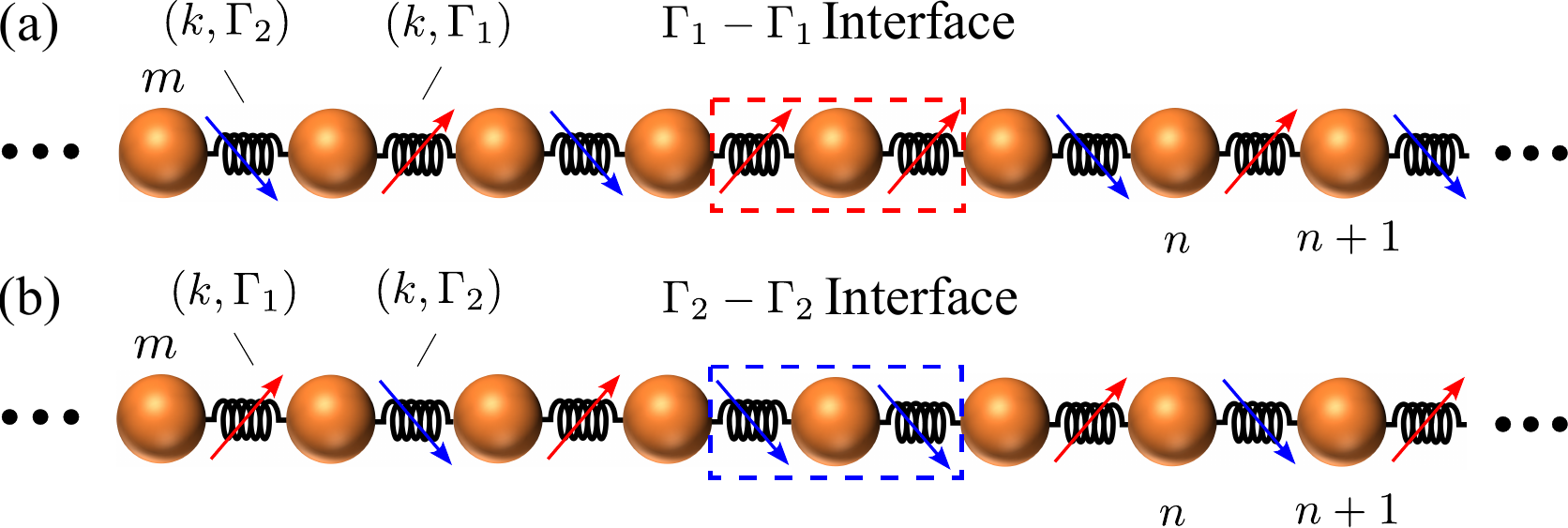}}
    % \vspace{-8pt}
    \caption{Schematics of 1D lattices with spatially-modulated nonlinearity featuring amplitude-induced interfaces. (a) $\Gamma_1-\Gamma_1$ interface with adjacent hardening nonlinear springs. (b) $\Gamma_2-\Gamma_2$ interface with adjacent softening nonlinear springs.} 
    \label{fig:Schematics}
\end{figure}

\begin{figure*}[htbp]
    \centerline{ \includegraphics[width=1\textwidth]{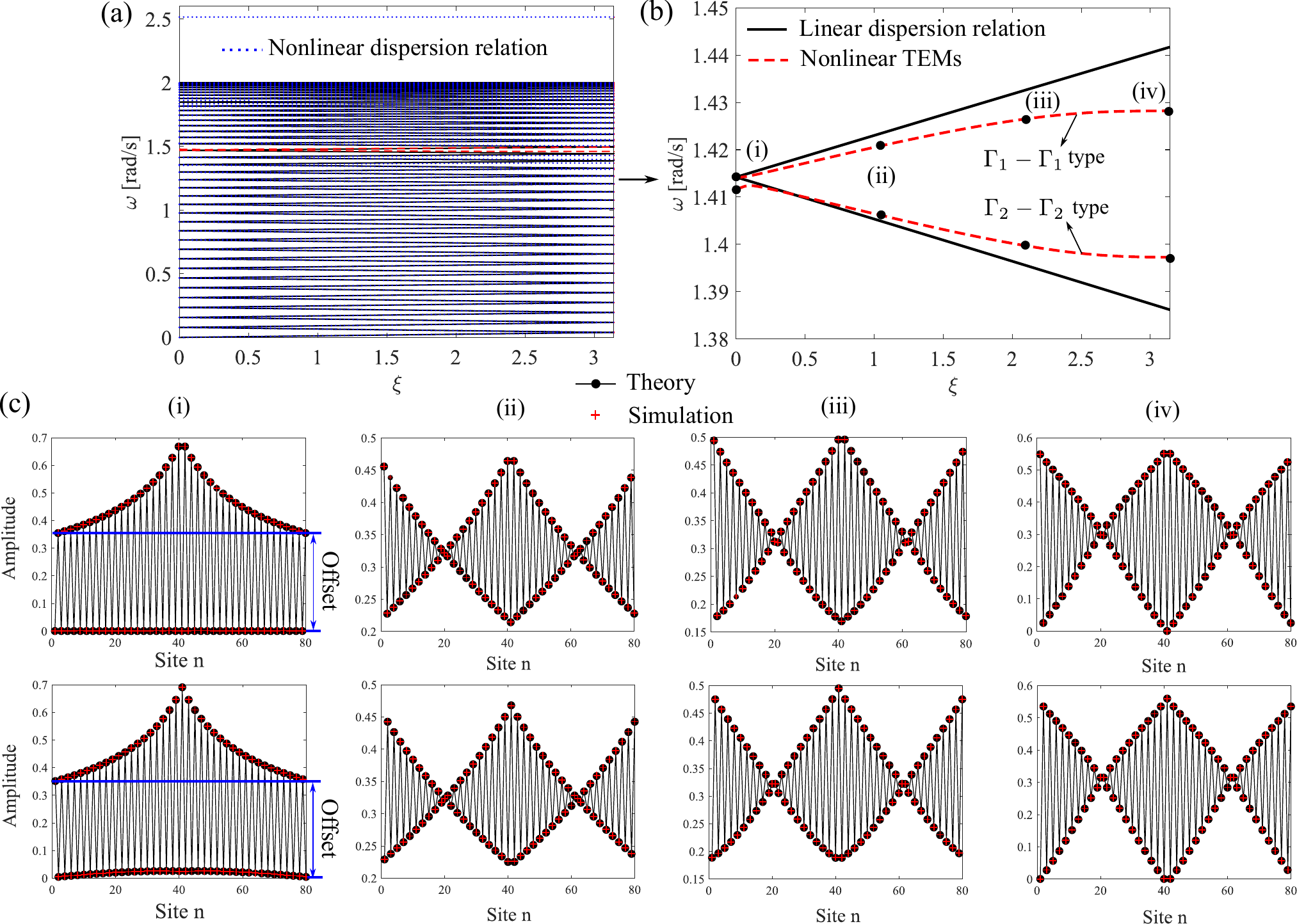}}
    % \vspace{-8pt}
    \caption{Amplitude-induced topological edge modes. (a) Linear (black solid lines) and nonlinear (blue dotted lines) dispersion relations of an extended unit cell with spatially-modulated nonlinearity, featuring an amplitude-induced interface. (b) Zoomed-in view of the two topological edge modes (red dashed lines) for excitation amplitude $A_0=3$. (c) Nonlinear modal shapes of the two TEMs for 4 dispersion points at (i) $
    \xi=0$, (ii) $\xi=\pi/3$, (iii) $\xi=2\pi/3$, and (ii) $\xi=\pi$. (Upper: $\Gamma_1-\Gamma_1$ type; Lower: $\Gamma_2-\Gamma_2$ type), showing excellent agreement between theory (black solid lines with dot markers) and simulation (red ``plus" markers).} 
    \label{fig:Figure1}
\end{figure*}

\begin{figure}[htbp]
    \centerline{ \includegraphics[width=0.5\textwidth]{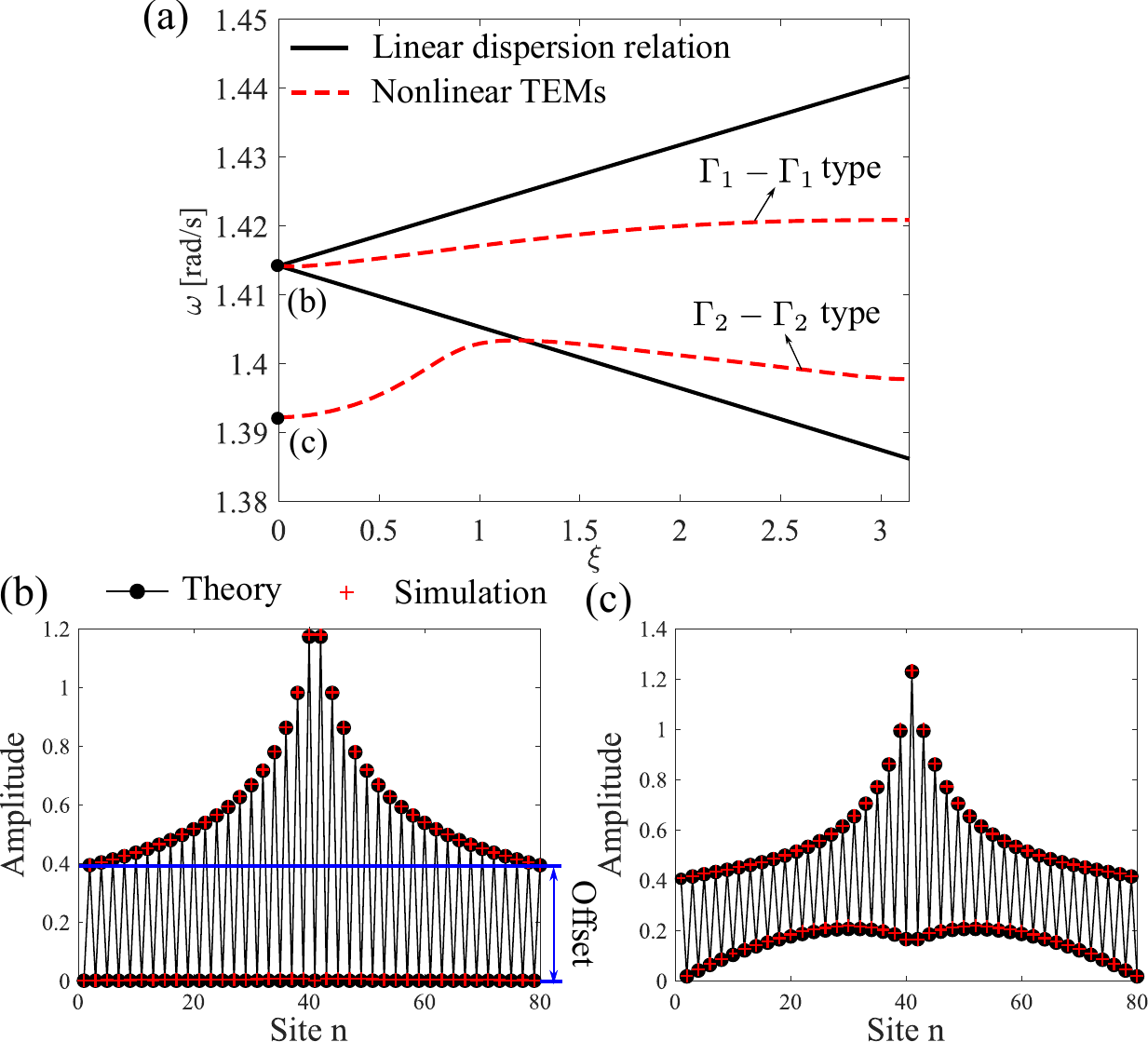}}
    % \vspace{-8pt}
    \caption{Amplitude-dependent properties of nonlinear topological edge modes. (a) Nonlinear (red dashed lines) dispersion relations of TEMs for $A_0=4$. Modal shapes of (b) the $\Gamma_1-\Gamma_1$ type and (c) the $\Gamma_2-\Gamma_2$ type interfaces at $\xi=0$, exhibiting more pronounced spatial localizations at the interfaces compared to their counterparts obtained for $A_0=3$, i.e., Fig.~\ref{fig:Figure1}(c)-(i).} 
    \label{fig:Figure2}
\end{figure}

We first consider 1D spring mass chains of identical masses $m$ and  spatially-modulated nonlinear springs. Specifically, these springs are set to have identical linear spring constants $k$, while they can exhibit weakly cubic nonlinearity of different types (signs). The resorting force in such a spring can be expressed as
\begin{equation}\label{Nonlinear_force}
f_{1,2}=k\delta+\epsilon \Gamma_{1,2}\delta^3,
\end{equation}
where $\epsilon$ is a small positive parameter, $\delta$ denotes the stretching in the spring, and $\Gamma_{1,2}$ are parameters to control the type of the nonlinearity ($\Gamma_{1,2}=1$ for hardening nonlinearity and $\Gamma_{1,2}=-1$ for softening nonlinearity). By properly distributing these nonlinear springs of different types over a lattice, we aim to create an effective interface as we increase the amplitude of excitation, while the interface vanishes at low amplitudes. To achieve such an amplitude-induced interface, we construct two possible configurations in 1D lattices with spatially-modulated nonlinearity, whose schematics are shown in Fig.~\ref{fig:Schematics}, and denote the interface with adjacent hardening nonlinear springs as $\Gamma_1-\Gamma_1$ type and the interface with adjacent softening nonlinear springs as $\Gamma_2-\Gamma_2$ type.

We now proceed to theoretically reveal the existence of topological edge modes associated with the two amplitude-induced interfaces. To this end, we resort to the equivalent eigenvalue approach, recently proposed to study the nonlinear dispersion relations of  1D and 2D lattices with alternating hardening and softening nonlinearity but without interfaces  \cite{Jiao_PRB2025}. The key concept of this approach is to convert nonlinear wave equations to an equivalent eigenvalue problem. To achieve this, we need to approximate all the nonlinear terms in the governing equations to equivalent linear terms. We first invoke the plane wave assumption for the solution
\begin{equation}\label{Plane wave solution}
u_{n}=\frac{A}{2}\psi_n e^{i\theta_n}+c.c., 
\end{equation}
where $A$ denotes wave amplitude, $\psi_n$ is a nonlinear modal component, $\theta_n=\xi n-\omega t$ is a spatiotemporal variable with $\xi$ and $\omega$ being the nondimensional wavenumber and the nonlinear frequency, respectively, and $c.c.$ denotes the complex conjugate of the proceeding term. Taking the force term between the masses $n-th$ and $(n+1)-th$ for example, and using Eq.~\ref{Plane wave solution}, it can be approximated as
\begin{equation}\label{Force_approximation}
\begin{aligned}
&f_n=k(u_{n+1}-u_{n})+\epsilon \Gamma (u_{n+1}-u_{n})^3\\
&\approx[k_2^e(A,\psi_{n},\psi_{n+1})\psi_{n+1}-k_1^e(A,\psi_{n},\psi_{n+1})\psi_{n}]e^{i\theta_n}+c.c.\\
&\approx[k_2^e(A,\psi^0_{n},\psi^0_{n+1})\psi_{n+1}-k_1^e(A,\psi^0_{n},\psi^0_{n+1})\psi_{n}]e^{i\theta_n}+c.c..
\end{aligned}
\end{equation}
In Eq.~\ref{Force_approximation}, higher-frequency terms are ignored in the first approximation, and $k_1^e$ and $k_2^e$ depend on the wave amplitude $A$ and the nonlinear modal components $(\psi_{n},\psi_{n+1})$, which are replaced by their linear counterparts  $(\psi^0_{n},\psi^0_{n+1})$ in the second approximation (see Appendix for explicit expressions), following the treatments adopted in \cite{Jiao_PRB2025}. Applying this treatment to all nonlinear forces in the lattice and imposing the Bloch condition to the first ($n=1$) and last ($n=N$) masses, we are able to transform the nonlinear wave equations to the following eigenvalue problem
\begin{equation}\label{Eigen_problem}
\left[-\omega^2\mathbf{M}-\mathbf{K}(\xi_0,A_0,\bar{\boldsymbol{\psi}}^0)\right]\bar{\boldsymbol{\psi}}=\mathbf{0},
\end{equation}
where $\mathbf{M}$ is a mass matrix, $\mathbf{K}(\xi_0,A_0,\bar{\boldsymbol{\psi}}^0)$ is the global stiffness matrix depending on the imposed wavenumber $\xi_0$ and the amplitude $A_0$ for an initial excitation, and the normalized linear modal vector $\bar{\boldsymbol{\psi}}^0=\boldsymbol{\psi}^0/\|\boldsymbol{\psi}^0\|$  (see Appendix for the explicit components in $\mathbf{K}$ where the Bloch condition is implemented), and $\bar{\boldsymbol{\psi}}=\boldsymbol{\psi}/\|\boldsymbol{\psi}\|$ is the normalized nonlinear modal vector. By solving Eq.~\ref{Eigen_problem}, we obtain a nonlinear dispersion relation $(\xi_0,\omega)$ and a nonlinear modal vector $\bar{\boldsymbol{\psi}}^1$. Moreover, $\bar{\boldsymbol{\psi}}^1$ can be used to update the stiffness matrix $\mathbf{K}(\xi_0,A_0,\bar{\boldsymbol{\psi}}^1)$ in Eq.~\ref{Eigen_problem}, resulting in an updated eigenvalue problem. Then, we can set either an iteration number or a tolerance $\tau$ between the nonlinear modal vectors at the current and next steps (i.e., $\Delta\bar{\boldsymbol{\psi}}<\tau$), upon which we can end the iterative process with results that meet our satisfaction. 

We apply the theoretical framework described above to two chains with amplitude-induced interfaces of $\Gamma_1-\Gamma_1$ type and $\Gamma_2-\Gamma_2$ type, respectively, as shown in Fig.~\ref{fig:Schematics}. Each chain has 40 nonlinear unit cells (20 unit cells on each side of the interface), which is treated as an extended unit cell in the Bloch analysis. Using a set of toy parameters ($m=1$, $k=1$, $\epsilon=0.1$, $\Gamma_1=1$, $\Gamma_2=-1$ with standard SI units adopted throughout the paper and omitted for simplicity), Fig.~\ref{fig:Figure1}(a) displays the linear (blue dotted lines) and nonlinear (black solid lines) dispersion relations of the extended unit cell, the latter of which is obtained for an excitation amplitude $A_0=3$.  We identify the emergence of two topological edge modes highlighted as red dashed lines (upper: $\Gamma_1-\Gamma_1$ type; lower: $\Gamma_2-\Gamma_2$ type) with zoomed-in details compared to their linear counterparts in Fig.~\ref{fig:Figure1}(b). To examine their spatial characteristics, we plot in Fig.~\ref{fig:Figure1}(c) the displacement amplitudes (i.e., modal shapes) for four dispersion points along the wavenumber $\xi$ for each topological edge mode. The two modal shapes at $\xi=0$ are reminiscent of the linear topological edge modes \cite{pal2017edge}, albeit with displacement offsets to establish the effective alternating stiffnesses. Surprisingly, the modal shapes at other wavenumbers (i.e., $\xi=\pi/3$, $2\pi/3$, $\pi$) exhibit wavenumber-dependent spatial patterns that are fundamentally different from the linear ones. 

The existence of these nonlinear topological edge modes can also be predicted by evaluating the Zak phases of the nonlinear unit cells (i.e., two identical masses connected by alternating nonlinear springs associated with $\Gamma_1$ and $\Gamma_2$) using their bulk bands \cite{zak1989berry,xiao2014surface}. Based on a previous study for the bulk modes of these nonlinear unit cells \cite{Jiao_PRB2025}, it can be shown that when $\Gamma_1>\Gamma_2$, the Zak phase is $Z=0$, while  $Z=1$ for $\Gamma_1<\Gamma_2$. Thus, the existence of the presented nonlinear TEMs stems from the amplitude-induced interfaces between two nonlinear lattices with distinct Zak phases.

To corroborate these theoretical findings, we employ the runge-kutta method to numerically solve the nonlinear governing equations derived based on Eq.~\ref{Nonlinear_force} for chains consisting of extended unit cells. Specifically, we construct a chain of one extended unit cell for  case (i)  $\xi=0$, while a chain of six extended unit cells for case (ii) $\xi=\pi/3$, (iii) $2\pi/3$, and (iv) $\pi$. We connect the first and last masses by a spring to establish the Born–von Karman boundary condition for Bloch wave responses. To impose an initial excitation, we rely on the theoretically-predicted nonlinear frequency $\omega$ and modal vector $\bar{\boldsymbol{\psi}}$ for excitation amplitude $A_0=3$ to create the initial displacement and velocity profiles. After a steady-state response is reached in the simulation, we plot in Fig.~\ref{fig:Figure1}(c) the corresponding displacement amplitude of one extended unit cell as red ``plus" markers. In comparison with the theoretical results (black solid lines with dot markers), we observe excellent agreement between theory and simulation, unequivocally confirming the existence of the amplitude-induced topological edge modes with unusual wavenumber-dependent spatial patterns (see Movie S1). 

Next, we theoretically and numerically explore the amplitude-dependent properties of the nonlinear topological edge modes. As we increase the excitation amplitude from $A_0=3$ to $A_0=4$, the two nonlinear TEMs are further separated at $\xi=0$, as shown in Fig.~\ref{fig:Figure2}(a), with their modal shapes displayed in Figs.~\ref{fig:Figure2}(b) and (c) for the $\Gamma_1-\Gamma_1$ type and $\Gamma_2-\Gamma_2$ type, respectively. Compared to the previous results (i.e., Fig.~\ref{fig:Figure1}(c)-(i)), the two modal shapes are more localized at the interfaces, indicating that the degree of spatial localization can be effectively tuned by simply controlling the excitation amplitude (see Movie S2). 

\begin{figure}[htbp]
    \centerline{ \includegraphics[width=0.5\textwidth]{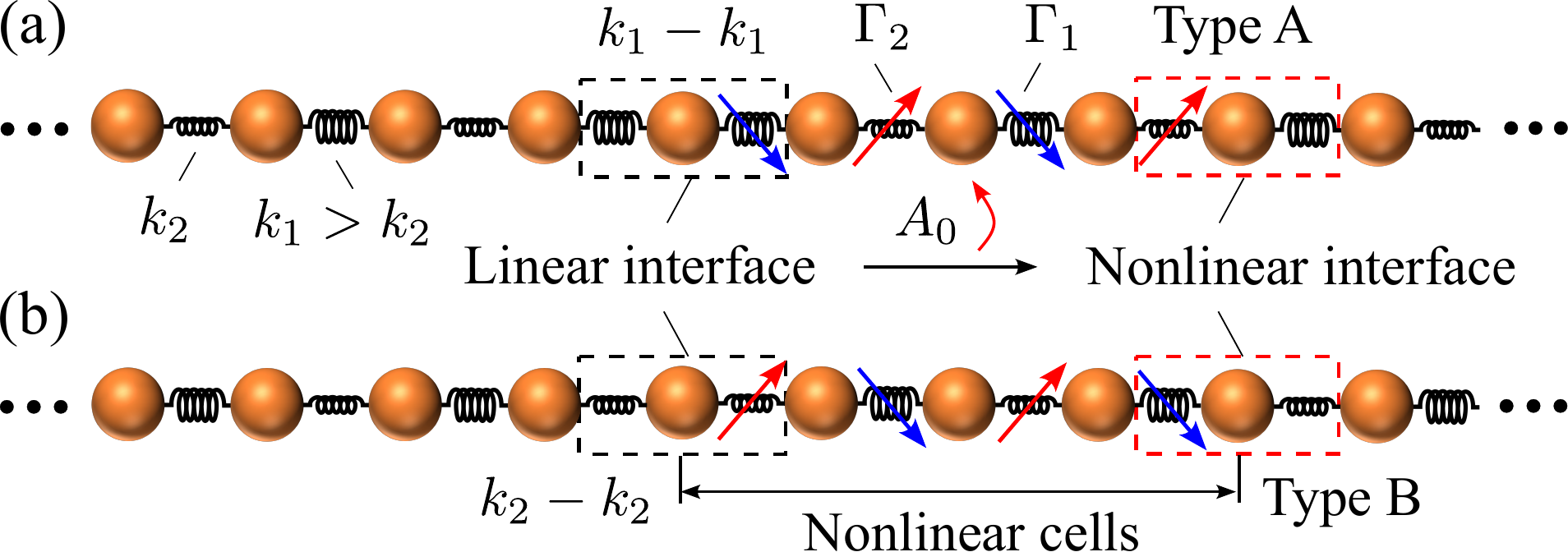}}
    % \vspace{-8pt}
    \caption{Schematics of 1D lattices with initial linear interfaces and amplitude-controlled nonlinearity interfaces: (a) Initial $k_1-k_1$ type linear interface and type A nonlinear interface; (b) Initial $k_2-k_2$ type linear interface and type B nonlinear interface.} 
    \label{fig:Schematics2}
\end{figure}

We proceed to demonstrate that spatially-modulated nonlinearity can be exploited to relocate  an existing interface and its topological edge modes. To this end, we consider two extended unit cells that feature two types of interface in the linear regime, i.e., $k_1-k_1$ type and  $k_2-k_2$ type (note $k_1=1.4>k_2=0.9$). Then, we apply  nonlinearity of alternating types ($\Gamma_1=-1$ and $\Gamma_2=1$) to unit cells next to the linear interface (nonlinear cells) to form a nonlinear interface of type A (or type B), as shown in Fig.~\ref{fig:Schematics2}. As we increase the excitation amplitude, the alternating nonlinear effects can modify the equivalent stiffnesses of the nonlinear springs in a desired way that results in a nonlinear interface at a different location.

\begin{figure}[htbp]
    \centerline{ \includegraphics[width=0.5\textwidth]{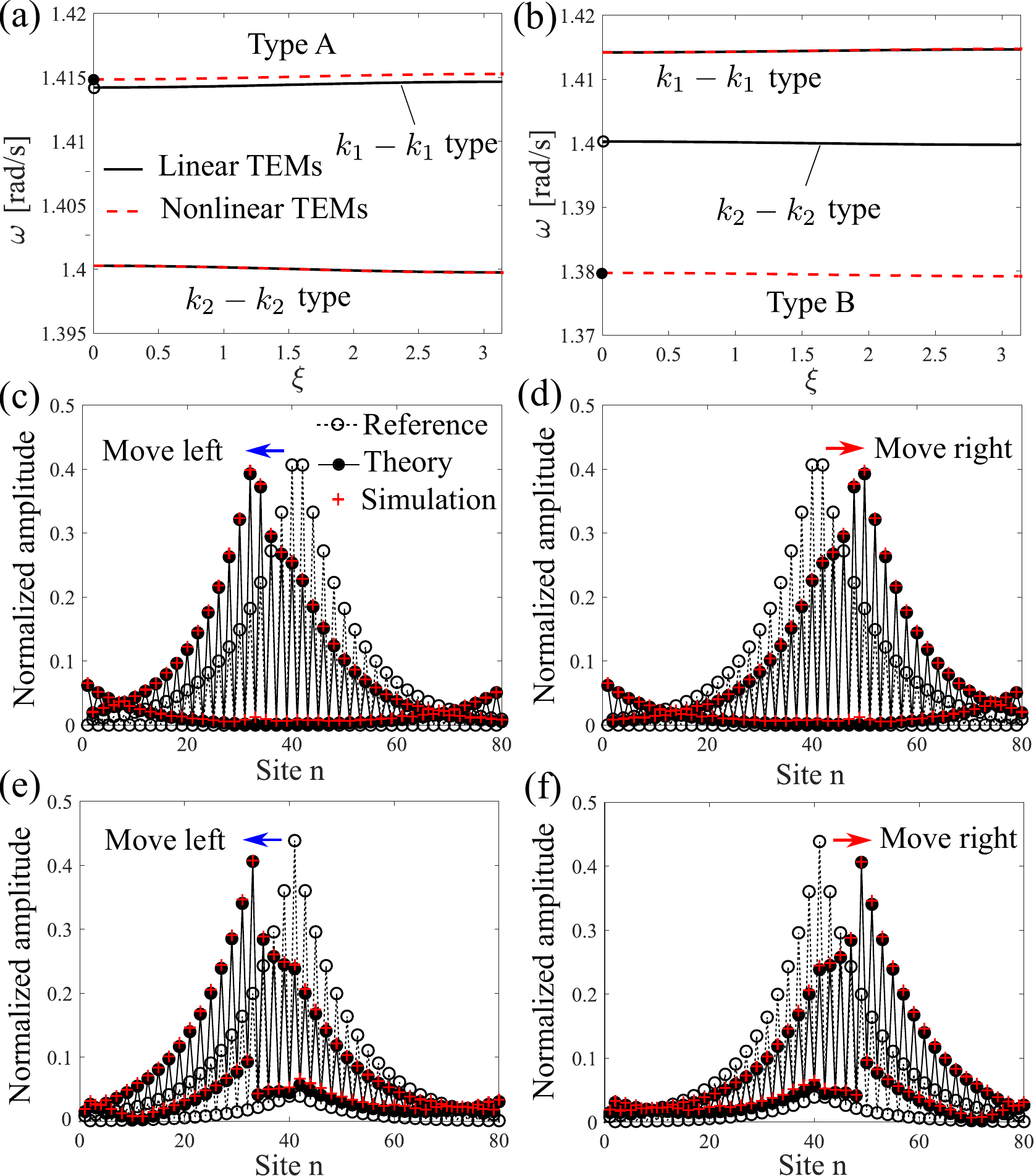}}
    % \vspace{-8pt}
    \caption{Exploiting alternating nonlinearity for amplitude-controlled interfaces and topological edge modes. Linear and nonlinear TEMs obtained for $A_0=5$ of an extended unit cell with (a) initial $k_1-k_1$ type linear interface and type A nonlinear interface and (b) initial $k_2-k_2$ type linear interface and type B nonlinear interface.  Modal shapes of (c-d) type A and (e-f) type B nonlinear TEMs at $\xi=0$ displaying (c,e) left-shifted and (d,f) right-shifted spatial localizations.} 
    \label{fig:Figure3}
\end{figure}

Specifically, we place 8 nonlinear cells on the left or right side of a linear interface of $k_1-k_1$ type or $k_2-k_2$ type, which is initially located in the middle of a chain of 40 unit cells (i.e., the extended unit cell). We display the linear (black solid lines) and nonlinear (red dashed lines for $A_0=5$) dispersion relations of the two topological edge modes in Figs.\ref{fig:Figure3} (a) and (b) for two chains with linear interfaces of $k_1-k_1$ type and $k_2-k_2$ type, respectively. Interestingly, we observe minor frequency shifts for type A nonlinear TEM and large frequency shifts for type B nonlinear TEM. In Figs.\ref{fig:Figure3} (c) and (d), we plot the theoretically predicted modal shapes of type A nonlinear TEMs at $\xi=0$, which are normalized to unit vectors and highlighted by black solid lines with dot markers.  For reference, we superimpose the normalized linear topological modal shape of $k_1-k_1$ type as black dashed lines with circle markers. From a visual comparison between linear and nonlinear TEMs (see Movie S3), we observe clearly left-shifted and right-shifted spatial localizations (i.e., nonlinear interfaces), matching well with the simulation results (red ``plus" markers). As reported in Figs.\ref{fig:Figure3} (e) and (f), we repeat the above analysis to show the amplitude-controlled spatial localization for type B nonlinear TEMs. Notably, these nonlinear properties are amplitude-dependent and therefore can be further tuned by changing the excitation amplitude.

In summary, we have theoretically uncovered and numerically confirmed the existence of amplitude-induced nonlinear topological edge modes associated with interfaces of two different types that are ``invisible" in the linear regime, in 1D lattices embedded with spatially-modulated nonlinearity. These nonlinear TEMs exhibit unconventional wavenumber-dependent spatial characteristics that are fundamentally distinct from their linear counterparts. Moreover, we have leveraged alternating nonlinearity to control the location of interfaces and their TEMs via a simple control of the excitation amplitude. This work not only uncovers new nonlinear topological physics, but also exploits its potential for novel control of topological edge modes without resorting to any external intervention.

\section*{Data availability}
The code and data that support the findings of this study are available upon reasonable request from the corresponding authors.

\section*{Conflict of interest}
The authors declare no conflict of interest.

\section*{Acknowledgments}
This work was supported by the National Natural Science Foundation of China (grant number 12402105), the Fundamental Research Funds for the Central Universities, and Shanghai Gaofeng Project for University Academic Program Development. S. Chen acknowledges the National Natural Science Foundation of China (No. 12472165 and 12102222). W. Li acknowledges the National Natural Science Foundation of China (No. 12472057).

\setcounter{figure}{0}
\setcounter{equation}{0}
\renewcommand{\thefigure}{S\arabic{figure}}
\renewcommand{\theequation}{S\arabic{equation}}
\onecolumngrid
\section*{Appendix}
The expressions of $k_1^e(A,\phi^0_{n},\phi^0_{n+1})$ and $k_2^e(A,\phi^0_{n},\phi^0_{n+1})$ in Eq.~\ref{Force_approximation} are given as

\begin{equation}\label{k1e_k2e_expression}
\begin{aligned}
k_1^e(A,\psi^0_{n},\psi^0_{n+1})&=\bar{k}+\frac{\epsilon\Gamma A^2}{4} \left[2\|\psi^0_{n+1}\|^2-\psi^0_n(\psi^0_{n+1})^*+\|\psi^0_n\|^2\right]\\
k_2^e(A,\psi^0_{n},\psi^0_{n+1})&=\bar{k}+\frac{\epsilon\Gamma A^2}{4} \left[\|\psi^0_{n+1}\|^2-(\psi^0_n)^*\psi^0_{n+1}+2\|\psi^0_n\|^2\right],
\end{aligned}
\end{equation}
where $\bar{k}=k+\frac{\epsilon\Gamma A^2}{2} \left[\|\psi^0_{n+1}\|^2-(\psi^0_n)^*\psi^0_{n+1}-\psi^0_n(\psi^0_{n+1})^*+\|\psi^0_n\|^2\right]$ and $(\cdot)^*$ denotes the complex conjugate of a quantity.  

If the Bloch condition is applied to the first ($n=1$) and last ($n=N$) masses in the chain, the corresponding components, excluding any contributions from other masses, in the global stiffness matrix $\mathbf{K}$ are 

\begin{equation}\label{k1e_k2e_expression}
\begin{aligned}
K_{11}({\xi})&=-\tilde{k}-\frac{\epsilon\Gamma A^2}{4} \left[\|\psi^0_{1}\|^2-\psi^0_1(\psi^0_{N})^*e^{i\xi}+2\|\psi^0_N\|^2\right],\\
K_{1N}({\xi})&=(\tilde{k})^*e^{-i\xi}+\frac{\epsilon\Gamma A^2}{4} \left[2\|\psi^0_{1}\|^2e^{-i\xi}-\psi^0_N(\psi^0_{1})^*e^{-2i\xi}+\|\psi^0_N\|^2e^{-i\xi}\right],\\
K_{N1}({\xi})&=\tilde{k}e^{i\xi}+\frac{\epsilon\Gamma A^2}{4} \left[\|\psi^0_{1}\|^2e^{i\xi}-\psi^0_1(\psi^0_{N})^*e^{2i\xi}+2\|\psi^0_N\|^2e^{i\xi}\right],\\
K_{NN}({\xi})&=-(\tilde{k})^*-\frac{\epsilon\Gamma A^2}{4} \left[2\|\psi^0_{1}\|^2-\psi^0_N(\psi^0_{1})^*e^{-i\xi}+\|\psi^0_N\|^2\right],
\end{aligned}
\end{equation}
where $\tilde{k}=k+\frac{\epsilon\Gamma A^2}{2} \left[\|\psi^0_{1}\|^2-(\psi^0_1)^*\psi^0_{N}e^{-i\xi}-\psi^0_1(\psi^0_{N})^*e^{i\xi}+\|\psi^0_N\|^2\right]$.

\bibliographystyle{unsrt}
\bibliography{ref}
\end{document}